\documentclass[11pt,a4paper]{article}
\usepackage[T1]{fontenc}
\usepackage[utf8]{inputenc}
\usepackage{lmodern}
\usepackage[margin=2.5cm]{geometry}
\usepackage{amsmath,amssymb,booktabs,graphicx,xcolor,tikz,fancyvrb}
\usepackage[authoryear,round,longnamesfirst]{natbib}
\usepackage{microtype}
\usepackage{hyperref}
\hypersetup{colorlinks=true,linkcolor=blue!50!black,citecolor=blue!50!black,urlcolor=blue!50!black}
\usepackage{orcidlink}
\usetikzlibrary{positioning,arrows.meta,fit}

\newcommand{\proglang}[1]{\textsf{#1}}
\newcommand{\pkg}[1]{{\fontseries{m}\fontseries{b}\selectfont #1}}
\newcommand{\code}[1]{\texttt{#1}}
\newcommand{\email}[1]{\href{mailto:#1}{\normalfont\texttt{#1}}}
\makeatletter
\newcommand{\doi}{\begingroup\catcode`\_=12 \doi@}
\newcommand{\doi@}[1]{\href{https://doi.org/#1}{\normalfont\texttt{doi:#1}}\endgroup}
\makeatother
\DefineVerbatimEnvironment{Code}{Verbatim}{}
\DefineVerbatimEnvironment{CodeInput}{Verbatim}{fontshape=sl}
\DefineVerbatimEnvironment{CodeOutput}{Verbatim}{}
\newenvironment{CodeChunk}{\par\smallskip}{\par\smallskip}

\newcommand{\fct}[1]{\code{#1()}}
\hypersetup{
  pdftitle={BiblioVALOR: Bibliometric Data Cleaning, Analysis, and Interpretation with Built-In Validation in the Web Browser},
  pdfauthor={Anh-Duc Hoang},
  pdfkeywords={bibliometrics, science mapping, clustering stability, community detection, composite indicators, reproducibility, JavaScript}
}

\title{\pkg{BiblioVALOR}: Bibliometric Data Cleaning, Analysis, and Interpretation with Built-In Validation in the Web Browser}
\author{Anh-Duc Hoang~\orcidlink{0000-0002-0862-6724}\\[4pt]
  {\small Vietnam Institute for Advanced Study in Mathematics, Hanoi, Vietnam}\\
  {\small RMIT University Vietnam, Ho Chi Minh City, Vietnam}\\
  {\small \email{duchoang@viasm.edu.vn}}}
\date{}

\begin{document}

\maketitle

\begin{abstract}
Bibliometric reviews rest on many analytic choices, such as how records from
several databases are merged, which keywords enter a map, and which
clustering resolution and random start are used. However, the software that
produces the maps and rankings rarely reports whether a result would survive
a different choice. \pkg{BiblioVALOR} is open-source software, written in
\proglang{JavaScript}, that runs entirely in the web browser and covers the
usual workflow of science mapping: import and merging of \emph{Web of
Science}, \emph{Scopus}, \emph{OpenAlex} and other exports, performance
analysis, and conceptual, intellectual and social structure. Its distinctive
part is a validation module that reruns the main analyses under other random
seeds, resolutions, link normalizations, occurrence thresholds, bootstrap
samples and databases, measures agreement with the adjusted Rand index,
normalized mutual information and Kendall's $\tau$, lists contradictions
between indicators, and summarizes each check with a plain flag. The software
also implements a staged keyword-analysis workflow with reporting items and a
weighted composite indicator for actors with a three-part sensitivity test.
The analysis code has no third-party dependencies, runs unchanged in
\proglang{Node.js}, and is covered by 152 automated tests. We describe the
design and the statistical procedures, illustrate them on an open sample of
1,834 \emph{OpenAlex} records, and compare the results with \pkg{bibliometrix}
and \pkg{VOSviewer}.
\end{abstract}


\bibliographystyle{jss}

\section{Introduction} \label{sec:intro}

Bibliometric reviews have become a common way to map a research field, and a
small set of programs carries most of this work: \pkg{bibliometrix} for
\proglang{R} and its web interface \pkg{Biblioshiny}
\citep{Aria+Cuccurullo:2017}, \pkg{VOSviewer} \citep{vanEck+Waltman:2010},
\pkg{CiteSpace} \citep{Chen:2006} and \pkg{SciMAT}
\citep{Cobo+Lopez-Herrera+Herrera-Viedma:2012}. Reviews of these programs
describe what each computes and how they complement each other
\citep{Cobo+Lopez-Herrera+Herrera-Viedma:2011b,
Moral-Munoz+Herrera-Viedma+Santisteban-Espejo:2020}, and methodological
guides explain how to run the analyses \citep{Zupic+Cater:2015,
Donthu+Kumar+Mukherjee:2021}.

What these programs leave to the user is the question of robustness. A
keyword map can change with the occurrence threshold, a cluster solution with
the resolution parameter or the random start, an author ranking with the
database, and a merged data set with the way duplicates are matched.
\emph{Web of Science} and \emph{Scopus} differ in coverage and in the metadata
they hold \citep{Mongeon+Paul-Hus:2016, Visser+vanEck+Waltman:2021}, so
merging them is itself a source of error. \citet{Hoang:2025} turned these
concerns into reviewer questions for each stage of a bibliometric review and
proposed the VALOR framework for multi-source studies: verification of data
consistency, alignment of time periods, logging of documentation, overview of
result validation, and reproducibility. Carrying out these checks by hand
across several programs is slow, and some of them, such as rerunning a
clustering under many seeds and resolutions or comparing rankings across
databases, are impractical without software support.

\pkg{BiblioVALOR} \citep{Hoang:2026} was written to make these checks part of
the analysis. Its main contributions are:
\begin{enumerate}
  \item a step-by-step data consolidation, cleaning, and validation, following the VALOR framework \citep{Hoang:2025}
    (Section~\ref{sec:validation});
  \item a validation module that reruns each main analysis under other
    settings and data, measures agreement with standard partition and rank
    statistics, lists contradictions between indicators, and summarizes each
    check with a flag, following the VALOR framework \citep{Hoang:2025}
    (Section~\ref{sec:validation});
  \item an implementation of a staged keyword-analysis workflow with its
    reporting items, the Keywords-to-Knowledge (K2K) framework
    \citep{Pham+Luong+Hoang:review} (Section~\ref{sec:k2k});
  \item a weighted composite indicator for actors (researchers, institutions,
    or countries), following the steps of the OECD and JRC handbook on
    composite indicators \citep{OECD+JRC:2008}, with a three-part sensitivity
    test (Section~\ref{sec:impact}); and
  \item a design in which all computation happens on the user's computer, in
    a browser or in \proglang{Node.js}, with project and settings files that
    let others repeat an analysis without redistributing licensed exports
    (Section~\ref{sec:design}).
\end{enumerate}

The software is released under the MIT license, which is compatible with the
GNU General Public License. The source code is at
\url{https://github.com/anhduchoang/BiblioVALOR}, a live copy of the
application at \url{https://anhduchoang.github.io/BiblioVALOR/}, and an
archived release at \url{https://doi.org/10.5281/zenodo.25437071}.

The rest of the paper is organized as follows. Section~\ref{sec:related}
compares \pkg{BiblioVALOR} with existing software. Section~\ref{sec:design}
describes its design and the procedures behind the standard analyses.
Section~\ref{sec:validation} defines the validation module.
Section~\ref{sec:illustration} illustrates the software on an open sample,
using both its programming interface and its graphical interface.
Section~\ref{sec:comparison} compares its results with \pkg{bibliometrix} and
\pkg{VOSviewer}, and Section~\ref{sec:summary} discusses limitations and
plans.

\section{Related software} \label{sec:related}

Table~\ref{tab:software} summarizes the programs most often used for science
mapping. \pkg{bibliometrix} offers the widest range of analyses and, as an
\proglang{R} package, a scriptable interface; \pkg{Biblioshiny} puts a
\pkg{shiny} interface on top of it \citep{Aria+Cuccurullo:2017}. \pkg{VOSviewer} specializes in building,
clustering and visualizing bibliometric networks with the unified mapping and
clustering approach of \citet{Waltman+vanEck+Noyons:2010}; \pkg{CiteSpace}
focuses on time-sliced co-citation networks and emerging trends; \pkg{SciMAT}
implements the thematic evolution approach of
\citet{Cobo+Lopez-Herrera+Herrera-Viedma:2011a}. Each lets the user change the
settings that drive a result, but none of them, to our knowledge, provides a
dedicated module that reruns an analysis across settings, seeds, bootstrap
samples and databases and reports how far the result holds.

\begin{table}[t!]
\centering
\small
\begin{tabular}{lllll}
\toprule
Software & Language & Interface & Source code & Robustness checks \\
\midrule
\pkg{bibliometrix} & \proglang{R} & \proglang{R} functions, \pkg{shiny} & Open (GPL-3) & No \\
\pkg{VOSviewer} & \proglang{Java} & Desktop application & Not published & No \\
\pkg{CiteSpace} & \proglang{Java} & Desktop application & Not published & No \\
\pkg{SciMAT} & \proglang{Java} & Desktop application & Open & No \\
\pkg{BiblioVALOR} & \proglang{JavaScript} & Browser, \proglang{Node.js} modules & Open (MIT) & Yes \\
\bottomrule
\end{tabular}
\caption{\label{tab:software} Software for science mapping, as described in
the cited articles and the programs' documentation.}
\end{table}

\pkg{BiblioVALOR} is not meant to replace these programs. It reproduces the
standard analyses so that the checks can run on exactly the same data and
settings as the results they check, and it exports networks in the formats of
\pkg{Gephi} and \pkg{VOSviewer} so that users can continue elsewhere.
Section~\ref{sec:comparison} reports how closely its standard analyses agree
with \pkg{bibliometrix} and \pkg{VOSviewer}.

\section{Design and implementation} \label{sec:design}

\subsection{Architecture}

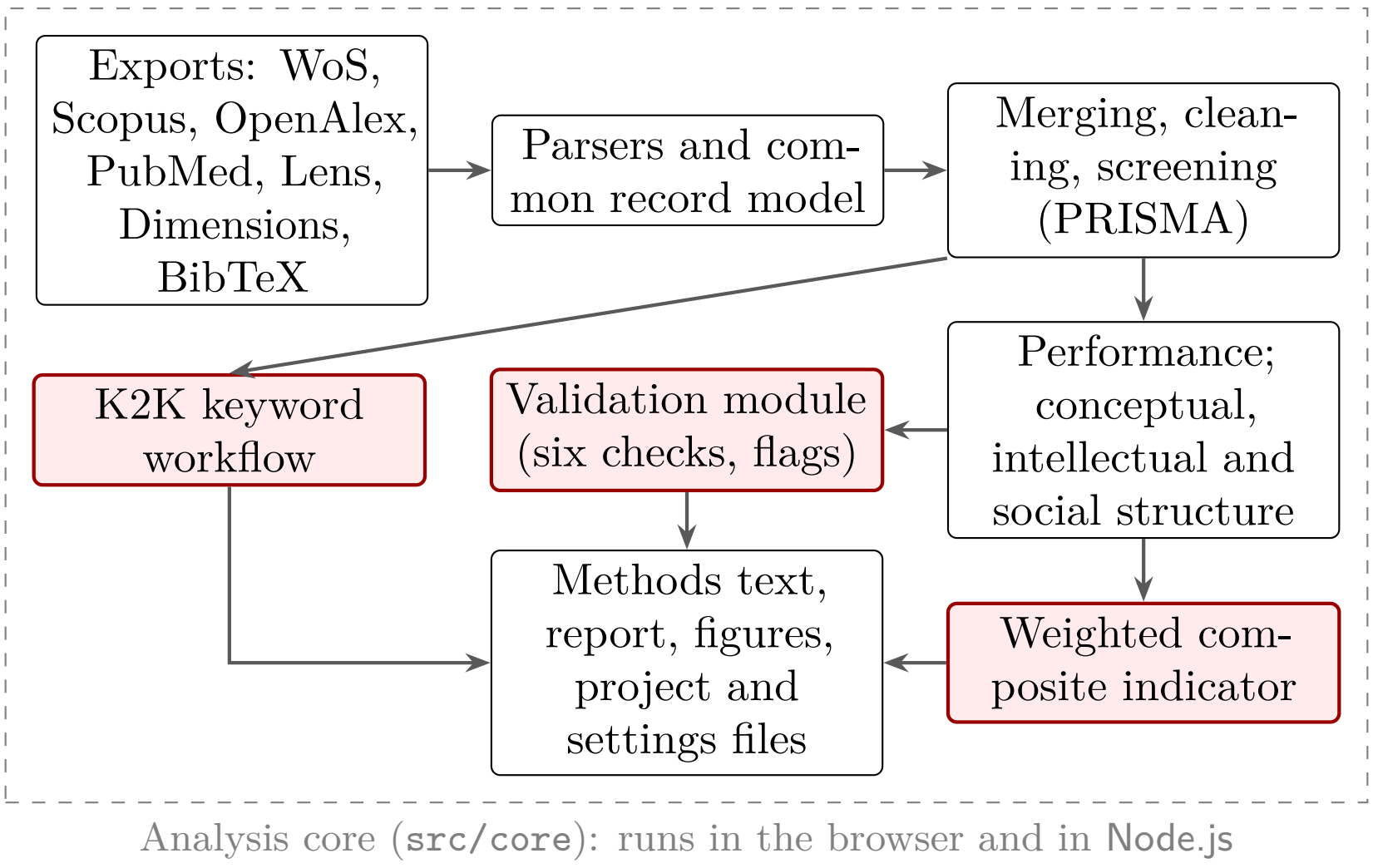
\begin{figure}[t!]
\centering
\begin{tikzpicture}[
  box/.style={draw, rounded corners=2pt, align=center, font=\small,
    minimum height=8mm, inner sep=3pt, text width=29mm},
  hl/.style={box, fill=red!8, draw=red!60!black, thick},
  arr/.style={-{Stealth[length=2mm]}, thick, gray!70!black},
  node distance=5mm and 5mm]
\node[box] (in) {Exports: WoS, Scopus, \mbox{OpenAlex}, PubMed, Lens, \mbox{Dimensions}, BibTeX};
\node[box, right=of in] (parse) {Parsers and common record model};
\node[box, right=of parse] (merge) {Merging, cleaning, screening (PRISMA)};
\node[box, below=of merge] (std) {Performance; conceptual, intellectual and social structure};
\node[hl, left=of std] (val) {Validation module (six checks, flags)};
\node[hl, left=of val] (k2k) {K2K keyword workflow};
\node[hl, below=of std] (imp) {Weighted composite indicator};
\node[box, left=of imp] (rep) {Methods text, report, figures, project and settings files};
\draw[arr] (in) -- (parse);
\draw[arr] (parse) -- (merge);
\draw[arr] (merge) -- (std);
\draw[arr] (std) -- (val);
\draw[arr] (merge.south west) -- (k2k.north);
\draw[arr] (std) -- (imp);
\draw[arr] (val) -- (rep);
\draw[arr] (k2k) |- (rep);
\draw[arr] (imp) -- (rep);
\node[draw, dashed, gray, inner sep=6pt, fit=(in) (parse) (merge) (std) (val) (k2k) (imp) (rep),
  label={[font=\footnotesize, gray]below:Analysis core (\code{src/core}): runs in the browser and in \proglang{Node.js}}] {};
\end{tikzpicture}
\caption{\label{fig:architecture} Structure of \pkg{BiblioVALOR}. Shaded boxes
are the parts described in Sections~\ref{sec:validation} to
\ref{sec:impact}. The interface layer (\code{src/ui}) calls the same
functions.}
\end{figure}

\pkg{BiblioVALOR} is written in plain \proglang{JavaScript} (ECMAScript
modules), with no build step and no third-party runtime libraries. It is
served as static files, from any web server or from a local folder, and works
offline once loaded. Uploaded files are read by the browser and are never sent
to a server. The code is split into two layers (Figure~\ref{fig:architecture}).
The analysis core (\code{src/core}) contains the parsers, merging, networks,
clustering, statistics, validation checks, keyword workflow and composite
indicator; it uses no browser interface and runs unchanged in \proglang{Node.js},
where it is tested. The interface layer (\code{src/ui}) builds the screens,
charts and network maps and keeps the state of a project.

Two optional connections are off by default and must be set up by the user:
a search of \pkg{OpenAlex} \citep{Priem+Piwowar+Orr:2022} to import records,
and a language model to polish the wording of the generated methods text,
either a hosted model with the user's own key or a model on the user's own
computer through an \proglang{OpenAI}-compatible local server. Keys stay in
the browser and are never written to project files, and only the methods
text, never the records, is sent to a model. A project file holds the records,
settings, decisions and notes in one JSON file; a separate settings file
holds everything except the records, so that an analysis of licensed exports
can be repeated by anyone with access to the same databases.

\subsection{Records and merging}

Each parser maps an export to a common record object with fields for
authors, affiliations, countries, institutions, title, source, year, document
type, DOI, author keywords, index keywords, cited references and citation
counts. Formats are detected from the file content. Duplicates are found in
two steps. Records with the same normalized DOI are joined. Remaining pairs
with the same first author and a publication year within one are compared by
the Dice coefficient of their title trigrams: pairs at or above 0.95 are
joined, and pairs between 0.85 and 0.95 are placed on a review list and
joined only if the user accepts them. Two records with different DOIs are
never joined automatically. Joined records keep the metadata of the database
ranked first in a user-set priority order, and the citation counts of every
database are kept. Cited references are joined across spellings and
databases by DOI, by \emph{arXiv} identifier, or by first author, year,
volume and first page; local citations are counted on the joined references.

\subsection{Networks and clustering}

Co-occurrence, co-citation, coupling and collaboration networks are built
from items per document. With $c_{ij}$ the number of documents containing
items $i$ and $j$, $o_i$ the number containing $i$, and $T=\sum_k o_k$, the
link weights can be left raw or normalized as
\begin{align*}
  &\frac{T\,c_{ij}}{o_i\,o_j}\ \text{(association strength)}, &
  &\frac{c_{ij}}{\sqrt{o_i o_j}}\ \text{(cosine)}, \\
  &\frac{c_{ij}}{o_i + o_j - c_{ij}}\ \text{(Jaccard)}, &
  &\frac{c_{ij}}{\min(o_i, o_j)}\ \text{(inclusion)},
\end{align*}
following \citet{vanEck+Waltman:2009}. Networks are clustered with an own
implementation of the Leiden algorithm \citep{Traag+Waltman+vanEck:2019},
which guarantees connected clusters, optimizing either modularity with a
resolution parameter $\gamma$ \citep{Newman+Girvan:2004},
\begin{equation} \label{eq:modularity}
  Q = \frac{1}{2m} \sum_{c} \Big( \sum_{i,j \in c} A_{ij} -
      \gamma \frac{K_c^2}{2m} \Big),
\end{equation}
where $A$ is the weighted adjacency matrix, $2m = \sum_{ij} A_{ij}$ and $K_c$
is the total strength of cluster $c$, or, for \pkg{VOSviewer}'s clustering,
the constant Potts model \citep{Traag+VanDooren+Nesterov:2011} on
\pkg{VOSviewer}'s similarity $s_{ij} = 2m\,A_{ij}/(k_i k_j)$
\citep{Waltman+vanEck+Noyons:2010}. A Louvain variant
\citep{Blondel+Guillaume+Lambiotte:2008}, without the refinement step, is kept
for comparison. All random choices come from a seeded generator (mulberry32);
by default the best of 10 starts, with seeds $s, s+1, \ldots, s+9$, is kept, so
a result depends only on the first seed and the number of starts.
Centralities (degree, strength, betweenness by \citealp{Brandes:2001},
harmonic closeness, eigenvector, PageRank) and Burt's constraint and effective
size \citep{Burt:1992} are computed for every network.

\subsection{Standard analyses}

The analyses follow the structure used by \pkg{bibliometrix} \citep{Aria+Cuccurullo:2017} and the VALOR framework
\citet{Hoang:2025}: performance (main information, annual production and
growth, authors with $h$, $g$ and $m$ indices and fractional counts, sources,
documents with global and local citations, countries, Lotka's law fitted by
least squares on the log-log distribution with a Kolmogorov--Smirnov check
following \citealp{Pao:1985}, and Bradford zones); conceptual structure
(co-occurrence network, thematic map using Callon's centrality and density,
\citealp{Callon+Courtial+Laville:1991}, thematic evolution,
\citealp{Cobo+Lopez-Herrera+Herrera-Viedma:2011a}, and factorial analysis by
correspondence analysis with Ward clustering); intellectual structure
(co-citation, \citealp{Small:1973}, bibliographic coupling,
\citealp{Kessler:1963}, and a historiograph, \citealp{Garfield:2004}); and
social structure (collaboration networks of authors, institutions or countries,
and a world map of country collaboration). Every chart can be saved as PNG or
TIFF at 300, 600 or 1200~dpi sized to a journal column, or as SVG; networks can
also be saved as GEXF for \pkg{Gephi} and as map and network files for
\pkg{VOSviewer}. Nothing changes the data without the user: suggested keyword
and author merges are accepted one at a time, screening filters require a
written reason, and a PRISMA 2020 flow diagram \citep{Page+McKenzie+Bossuyt:2021}
is drawn from the actual counts.

\subsection{Testing}

The analysis core is covered by 152 automated tests run with the test runner
built into \proglang{Node.js} (\code{node --test}). They check the parsers and
the merge against the answer key of a synthetic sample of 125 \emph{Web of
Science} and 93 \emph{Scopus} records with planted duplicates and planted
patterns (a bridge author, a rising author, a highly cited peripheral author,
a central but rarely cited author, and an incomplete final year); the Leiden
implementation against the known best modularity, 0.4198, of Zachary's
karate club network \citep{Zachary:1977}; betweenness against reference
values; each validation check against the patterns planted in the synthetic
sample; \pkg{VOSviewer} clustering against \pkg{VOSviewer} on two open
reference networks; and, with a minimal document stand-in, that every screen
of the interface renders. The synthetic sample is for testing only.

\section{The validation module} \label{sec:validation}

The validation module asks whether each main finding would survive a
different database, setting or random start, and where indicators disagree.
It puts into practice the verification and overview parts of the VALOR
framework \citep{Hoang:2025}. It runs six checks (Table~\ref{tab:checks}),
each ending with a flag: \emph{Holds} (the result is robust to the variations
tried), \emph{Check} (report it with care) or \emph{Weak} (do not rely on it
alone). The flags summarize one number against fixed cut-offs, and the full
result behind each flag is shown and exported with it.

Partitions are compared with the adjusted Rand index (ARI) of
\citet{Hubert+Arabie:1985}. For two partitions of the same $n$ items with
contingency counts $n_{uv}$, row sums $a_u$ and column sums $b_v$,
\begin{equation} \label{eq:ari}
  \text{ARI} = \frac{\sum_{uv}\binom{n_{uv}}{2} - E}
                    {\frac12\big[\sum_u\binom{a_u}{2} + \sum_v\binom{b_v}{2}\big] - E},
  \qquad
  E = \frac{\sum_u\binom{a_u}{2}\sum_v\binom{b_v}{2}}{\binom{n}{2}},
\end{equation}
computed on the items present in both partitions, and with normalized mutual
information using the arithmetic-mean normalization
\citep{Vinh+Epps+Bailey:2010}. Rankings are compared with Kendall's $\tau_b$
\citep{Kendall:1945}, which corrects for ties, and with Spearman's $\rho$.

\begin{table}[t!]
\centering
\small
\begin{tabular}{p{3.1cm}p{7.6cm}p{3.6cm}}
\toprule
Check & What is computed & Flag \\
\midrule
Network position and citations &
  Spearman's $\rho$ between five centralities of the co-authorship network
  and global and local citations; actors sorted into core, highly cited but
  peripheral, central but rarely cited, and peripheral. &
  Holds if $\rho$(betweenness, citations) $\ge 0.5$; Check if $\ge 0.2$. \\
Bridge authors &
  Betweenness, groups linked, share of ties outside the own group, effective
  size and brokerage role \citep{Gould+Fernandez:1989}. &
  Holds if the largest connected part has $\ge$ half of the actors; Check if
  $\ge$ a quarter. \\
Rising authors &
  Change in degree share and in citations per year between the last two
  time slices, combined as the mean of their $z$~scores. &
  Check when the last slice is incomplete or the data are thin. \\
Clustering stability &
  Reruns with 10 seeds, resolutions $0.5$ to $1.5$ times the chosen one, other
  normalizations, other thresholds and 20 bootstrap samples of documents;
  ARI and NMI with the reference; share of runs in which each term stays with
  its cluster; a suggested resolution. &
  Holds if mean ARI $\ge 0.75$; Check if $\ge 0.5$. \\
Source and threshold sensitivity &
  Rankings from each database alone against the merged data (Kendall's
  $\tau_b$ on the union of the top 20, shared top 10); term rankings at other
  occurrence thresholds. &
  Holds if the lowest $\tau_b \ge 0.7$; Check if $\ge 0.4$. \\
Contradiction list &
  Cases where two indicators point different ways (e.g., highly cited outside
  the data set but not inside it; central but rarely cited; a cluster that
  changes with the settings; an incomplete last year), each with its numbers
  and space for the author's explanation. &
  No flag; each item needs a written explanation. \\
\bottomrule
\end{tabular}
\caption{\label{tab:checks} The six checks of the validation module.}
\end{table}

The stability check deserves a note on what it measures. Seeds and starts test
the optimizer; resolutions, normalizations and thresholds test the analyst's
settings; bootstrap samples of documents test the data. The reported mean ARI
pools the seed, normalization, threshold and bootstrap runs; the resolution
runs are reported separately because a different resolution is expected to
give a different number of clusters. For the suggested resolution, each
candidate resolution is rerun with five seeds and scored by its agreement
across seeds and with neighboring resolutions. A term's stability is the share
of runs in which it shares a cluster with most of its reference cluster, and
the \emph{stable core} of a cluster is the set of terms that stay together in at
least 80\% of runs. The contradiction list does not judge: following
the earlier established VALOR framework \citep{Hoang:2025}, which asks authors to explain rather than juxtapose
misalignments between performance indicators and maps, it collects the cases
and asks the author for an explanation, which then appears in the report.

\subsection{Keyword workflow} \label{sec:k2k}

The K2K screen implements the seven stages of the Keywords-to-Knowledge
framework \citep{Pham+Luong+Hoang:review}: input, enrichment,
standardization, selection, representation, interpretation and reporting. The
user first states whether the review makes descriptive claims (minimum
reporting items) or claims about gaps, trends, or the state of knowledge
(extended items). At each stage the software computes what it can, for
example, the coverage of each keyword field, agreement between two coders by
Cohen's $\kappa$ read with the bands of \citet{Landis+Koch:1977}, the share of
occurrences changed by the thesaurus, and maps rebuilt at nearby occurrence
thresholds compared by ARI; it asks for the notes only the authors can give,
and it reports each item as met, partly met or missing. At the selection stage
it warns when the cap on the number of terms, rather than the threshold,
decides which terms enter the map, and reports the lowest threshold at which
the threshold starts to matter. For specificity it offers TF-IDF, an activity
index against a user-chosen reference set and their product on a log scale;
this is a specificity measure in the spirit of TF-KAI \citep{Chen+Xiao:2016},
not an implementation of it.

\subsection{Weighted composite indicator} \label{sec:impact}

The weighted impact screen scores actors (researchers and institutions,
institutions, researchers, or countries) on up to eight factors computed from
the documents they co-authored with full counting: production, citations
reported by the database, citations within the data set, policy uptake (a
count supplied by the user through an exported template, for example from
\pkg{Overton}, \citealp{Szomszor+Adie:2022}, or \emph{Altmetric} policy
mentions, \citealp{Haunschild+Bornmann:2017}), eigenvector centrality and
betweenness in the co-authorship network, the share of documents with
partners from other sectors, and the share of documents in the last five
years. A factor without data or without variation is left out. The steps
follow the handbook of \citet{OECD+JRC:2008}: normalize, weight, aggregate,
and test how much the result depends on each choice. Composite indicators
embed value judgements \citep{Saltelli:2007}, so the software exposes every
choice rather than fixing it.

Let $x_{ik}$ be the value of factor $k$ for actor $i$ and $z_{ik}$ its
normalized value: the percentile rank $(r_{ik}-1)/(N-1)$ with tied ranks
averaged (the default, robust to the skewed counts of citations and policy
mentions), min--max scaling, $\log(1+x)$ followed by min--max scaling, or a
$z$~score. With user weights $w_k \ge 0$ and $W = \sum_k w_k$, the score is
the weighted arithmetic mean $S_i = \sum_k w_k z_{ik}/W$ or the weighted
geometric mean $S_i = \prod_k (z_{ik} + 0.01)^{w_k/W}$, in which a weak factor
pulls the score down. When researchers and institutions are scored together
the user may link them: with link weights $v_{ij}$ from the author--affiliation
pairs of the export and a share $\lambda$ set by the user (default 0.3),
\begin{equation} \label{eq:link}
  S'_i = (1-\lambda)\,S_i + \lambda\,\frac{\sum_j v_{ij} S_j}{\sum_j v_{ij}},
\end{equation}
applied once, so that every score can be traced to its parts.

The sensitivity test has three parts: (1)~300 runs with each weight multiplied
by a uniform random factor in $[0.5, 1.5]$, reporting for each actor the
5th--95th percentile range of its rank and the share of runs in the top list,
and overall the mean Kendall's $\tau_b$ with the chosen ranking and the mean
share of the top list that stays; (2)~every other pair of normalization and
aggregation; and (3)~leaving out one factor at a time. The ranking is flagged
\emph{Holds} when the mean $\tau_b$ is at least 0.8 and at least 80\% of the
top list stays, \emph{Check} when the mean $\tau_b$ is at least 0.6, and
\emph{Weak} otherwise. Which factors and weights suit a given question, and
how policy uptake should be counted, are substantive choices left to the
user; the defaults are starting values.

\section{Illustration} \label{sec:illustration}

\pkg{BiblioVALOR} ships with an open sample of 1,834 articles and reviews from
\pkg{OpenAlex} that cite \citet{Pashler+McDaniel+Rohrer:2008} on learning
styles, drawn from data archived for another study
\citep{Hoang+Hoang:2026data, Hoang+Hoang:review}. \pkg{OpenAlex} metadata are
released under CC0, so the sample can be shared, and all results in this
section can be reproduced with the replication materials. Most users work in
the graphical interface (Section~\ref{sec:gui}); because the analysis core is
an ordinary set of \proglang{JavaScript} modules, the same analyses can be run
from a script, which is how we present them here. The code below is run with
\proglang{Node.js} from a folder that contains the \pkg{BiblioVALOR} source in
a subfolder \code{BiblioVALOR}.

\subsection{Reading and merging records}

\begin{CodeChunk}
\begin{CodeInput}
import { readFileSync } from "node:fs";
import { join, resolve } from "node:path";
import { pathToFileURL } from "node:url";
const base = resolve("./BiblioVALOR");
const core = pathToFileURL(join(base, "src", "core")).href + "/";
const { parseFile } = await import(core + "parsers/index.js");
const { mergeRecords } = await import(core + "merge.js");
const { computeLocalCitations } = await import(core + "citations.js");
const { applyCleaning } = await import(core + "clean.js");
const file = "learning-styles-openalex.json";
const dir = join(base, "samples", "learning-styles");
const text = readFileSync(join(dir, file), "utf8");
const parsed = parseFile(text, file);
const merged = mergeRecords(parsed.records);
const lc = computeLocalCitations(merged.records);
const recs = applyCleaning(lc.records, {});
console.log(parsed.format, parsed.records.length, merged.records.length,
  merged.reviewPairs.length);
\end{CodeInput}
\begin{CodeOutput}
openalex-json 1834 1834 1
\end{CodeOutput}
\end{CodeChunk}

\fct{parseFile} detects the format and returns the records with any warnings.
\fct{mergeRecords} found no automatic duplicates in this single-source sample
and placed one uncertain pair on the review list, which is left unmerged here.
\fct{computeLocalCitations} joined the 76,600 cited references and matched
2,666 of them to records in the data set. \fct{applyCleaning} applies a
thesaurus of accepted merges; here it is empty.

\subsection{Performance analysis}

\begin{CodeChunk}
\begin{CodeInput}
const { descriptives } = await import(core + "performance.js");
const d = descriptives(recs, { exportYear: 2026 });
console.log(d.timespan, d.documents, d.sources, d.authors,
  d.annualGrowthRate.toFixed(2));
\end{CodeInput}
\begin{CodeOutput}
2010–2025 1834 1269 4531 19.44
\end{CodeOutput}
\end{CodeChunk}

The export year is passed so that the growth rate stops before an incomplete
final year. Table~\ref{tab:main} gives the main information. Lotka's law fits
with an exponent of 3.87 ($R^2 = 0.95$; Kolmogorov--Smirnov statistic 0.008
against a critical value of 0.024), and the Bradford core holds 163 of 1,269
sources.

\begin{table}[t!]
\centering
\begin{tabular}{lr@{\hspace{2.5em}}lr}
\toprule
Item & Value & Item & Value \\
\midrule
Time span & 2010--2025 & Annual growth rate (\%) & 19.44 \\
Documents & 1,834 & Mean document age (years) & 6.55 \\
Sources & 1,269 & Mean citations per document & 33.12 \\
Authors & 4,531 & Co-authors per document & 2.73 \\
Author keywords & 6,326 & International co-authorship (\%) & 11.45 \\
Cited references & 76,600 & Single-authored documents & 527 \\
\bottomrule
\end{tabular}
\caption{\label{tab:main} Main information for the open sample.}
\end{table}

\subsection{Keyword co-occurrence}

\begin{CodeChunk}
\begin{CodeInput}
const { analyseNetwork } = await import(core + "network/analysis.js");
const net = analyseNetwork(recs, { field: "authorKeywords", minOcc: 3,
  topN: 80, normalization: "association", algorithm: "leiden",
  resolution: 1, seed: 1, starts: 10 });
console.log(net.nodes.length, net.edges, net.clusters.length,
  net.modularity.toFixed(3));
console.log(net.clusters[0].label);
\end{CodeInput}
\begin{CodeOutput}
80 1551 6 0.257
student motivation · student engagement · online learning
\end{CodeOutput}
\end{CodeChunk}

\begin{figure}[t!]
\centering
\includegraphics[width=\textwidth]{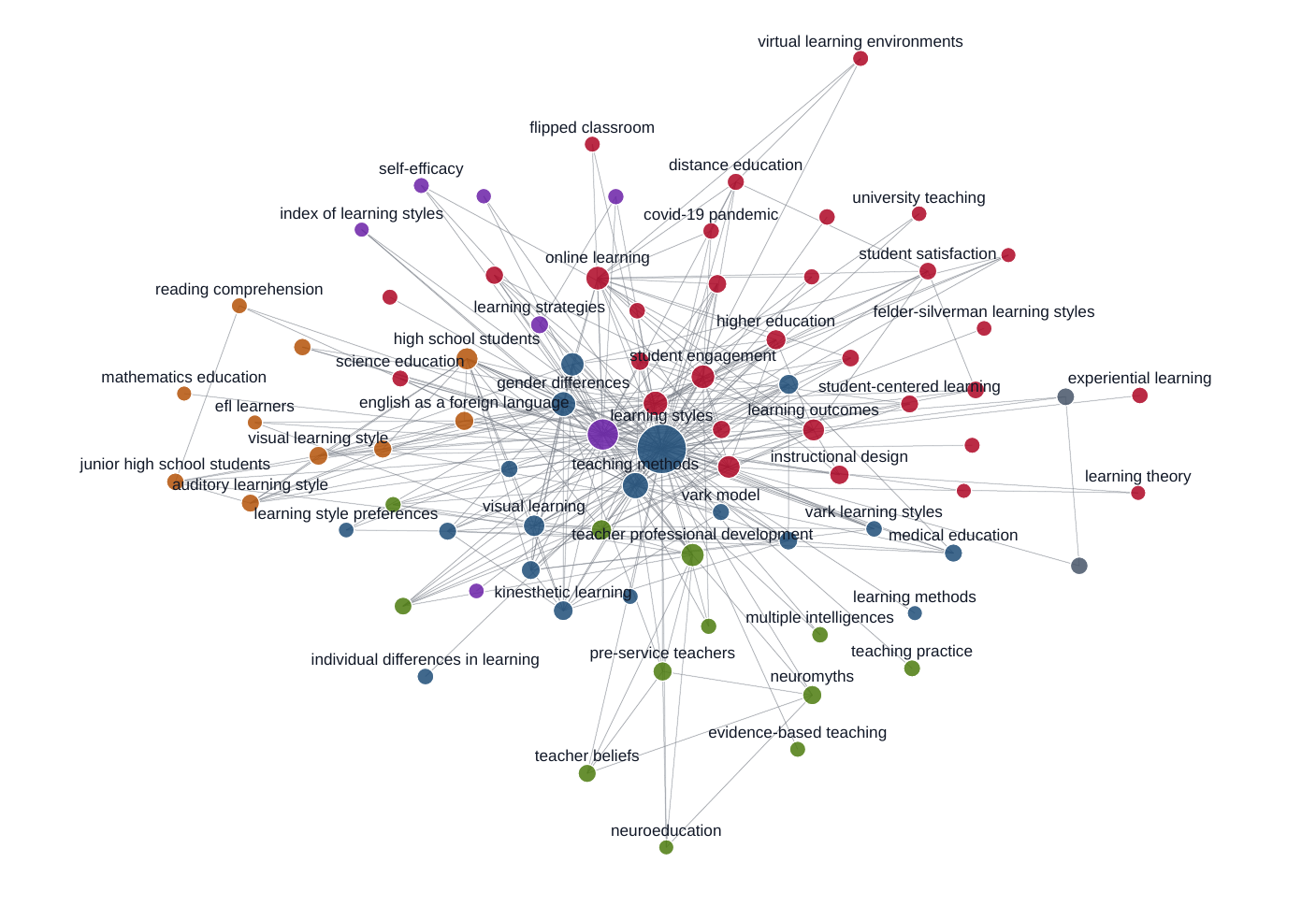}
\caption{\label{fig:cooc} Author-keyword co-occurrence map of the open
sample with the default settings. Node area is proportional to occurrences,
colors show the six Leiden clusters, and the 300 strongest links are drawn.
Overlapping labels are omitted.}
\end{figure}

The settings shown are the defaults: author keywords occurring at least three
times, the 80 most frequent, association strength, and Leiden at resolution 1
with the best of 10 starts. The map has 80 terms, 1,551 links, and six
clusters (Figure~\ref{fig:cooc}, Table~\ref{tab:clusters}). On the same
network, the Louvain variant finds the same partition (ARI = 1.00), and
\pkg{VOSviewer}'s clustering finds five clusters that agree with it at
ARI = 0.80, a reminder that the clustering method is itself an analytic
choice.

\begin{table}[t!]
\centering
\begin{tabular}{rrp{10.5cm}}
\toprule
Cluster & Terms & Three most frequent terms \\
\midrule
1 & 31 & student motivation; student engagement; online learning \\
2 & 18 & learning styles; teaching methods; gender differences \\
3 & 12 & teacher professional development; differentiated instruction; neuromyths \\
4 & 10 & high school students; English as a foreign language; visual learning style \\
5 & 7 & academic performance; learning strategies; study habits \\
6 & 2 & cognitive style; individual differences \\
\bottomrule
\end{tabular}
\caption{\label{tab:clusters} Clusters of the co-occurrence map.}
\end{table}

\subsection{Validation}

\begin{CodeChunk}
\begin{CodeInput}
const { clusteringStability } = await import(core +
  "validation/stability.js");
const st = clusteringStability(recs, net.settings,
  { seeds: 10, bootstraps: 20 });
console.log(st.flag, st.overallAri.toFixed(2),
  st.recommendation.resolution, st.recommendation.clusters);
\end{CodeInput}
\begin{CodeOutput}
check 0.69 1.25 7
\end{CodeOutput}
\end{CodeChunk}

\begin{figure}[t!]
\centering
\includegraphics[width=0.85\textwidth]{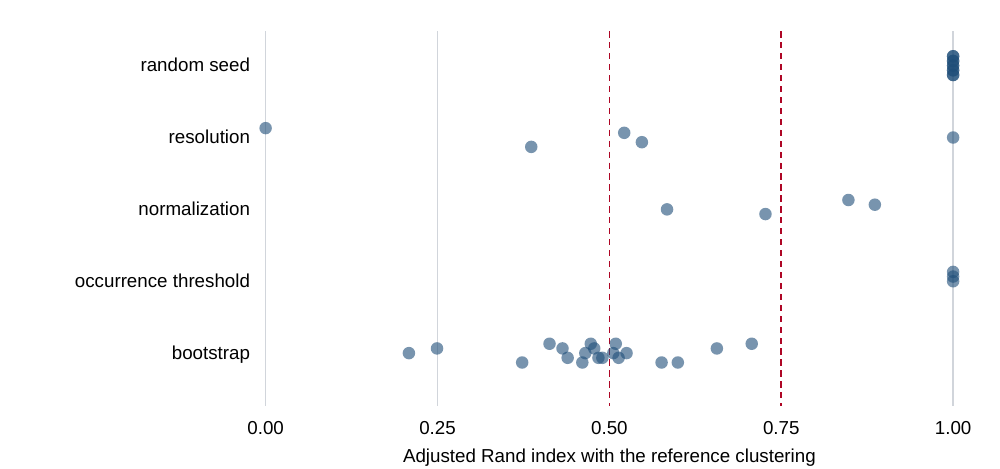}
\caption{\label{fig:stability} Agreement (ARI) of each rerun with the
reference clustering, by family of reruns. Dashed lines mark the cut-offs of
the flags (0.5 and 0.75). The resolution family includes the reference
resolution itself.}
\end{figure}

Table~\ref{tab:valresults} gives all six checks. The replication script
calls the other checks in the same way, with the functions
\fct{positionVsCitations}, \fct{bridgeActors}, \fct{risingAuthors},
\fct{sourceSensitivity}, \fct{thresholdSensitivity} and
\fct{contradictionList}.
Figure~\ref{fig:stability} shows the agreement of every stability rerun with
the reference clustering. The clusters do not depend on the random start (all
10 seeds give ARI = 1.00) or on the occurrence threshold, depend moderately on
the normalization (mean ARI 0.76), and depend strongly on which documents are
sampled (mean ARI 0.48 over 20 bootstrap samples). All six clusters keep most
of their terms together, and resolution 1.25, with seven clusters, gives the
most consistent partitions across seeds and neighboring resolutions.

\begin{table}[t!]
\centering
\small
\begin{tabular}{p{3.6cm}lp{8.3cm}}
\toprule
Check & Flag & Result \\
\midrule
Network position and citations & Check & Spearman's $\rho = 0.24$ between
  betweenness and global citations across 150 authors; 35 highly cited but
  peripheral authors; none central but rarely cited. \\
Bridge authors & Weak & No author links two or more groups; the largest
  connected part holds 6\% of authors. \\
Rising authors & Holds & 2015--2020 compared with 2021--2025; 69 rising
  authors first published in the last slice. \\
Clustering stability & Check & Mean ARI 0.69 across 37 reruns; suggested
  resolution 1.25 (seven clusters). \\
Source sensitivity & Check & One database only, so sources cannot be
  compared. \\
Threshold sensitivity & Holds & Mean Kendall's $\tau_b = 1.00$ at minimum
  occurrences 2, 4 and 5. \\
Contradiction list & -- & 35 items: 10 cited outside the field but not inside
  it, 10 highly cited but isolated, 5 with many papers and few citations, 10
  with few papers and many citations. \\
\bottomrule
\end{tabular}
\caption{\label{tab:valresults} Validation checks on the open sample with
default settings.}
\end{table}

Read together, the checks say that the author network of a citing set drawn
from many fields is fragmented, so bridge and centrality findings carry little
weight here; that the keyword clusters are stable to the optimizer and the
threshold but not to the sample of documents, so cluster boundaries should be
described with care and the stable cores reported; and that a second database
would be needed to test source sensitivity.

\subsection{Keyword workflow}

The selection stage of the K2K workflow shows that for every occurrence
threshold from 1 to 7 more than 80 terms qualify (874 at the default of
three), so the cap of 80 terms, not the threshold, decides the map. The lowest
threshold at which the threshold starts to matter is 20 occurrences, where 76
terms qualify and the clusters agree with the default ones at ARI = 0.95. For
the methods section, the point to justify is therefore the cap.

\subsection{Weighted composite indicator}

\begin{CodeChunk}
\begin{CodeInput}
const { weightedImpact } = await import(core + "impact.js");
const wi = weightedImpact(recs, { level: "institutions", minDocs: 2,
  normalisation: "rank", aggregation: "arithmetic", runs: 300, seed: 1 });
const s = wi.sensitivity;
console.log(wi.rows.length, wi.rows[0].actor, s.meanTau.toFixed(2),
  s.meanOverlap.toFixed(2), s.flag);
\end{CodeInput}
\begin{CodeOutput}
300 VANDERBILT UNIVERSITY 0.94 0.89 holds
\end{CodeOutput}
\end{CodeChunk}

The policy factor weight's input will be determined by users, regarding their argument across individual, institutional, or country levels. Regarding the current pilot stage, we did not have any policy measurement input yet, so the policy factor is left out, and the score combines production, citations, citations within the data set,
centrality, brokerage, and cross-sector ties; with recent activity at its
default weight of zero, it measures research impact and network position
only. Table~\ref{tab:impact} lists the top ten institutions with their rank
ranges under random weights. Under random weights, the ranking holds (mean
$\tau_b = 0.94$; on average 89\% of the top ten stay in the top ten). The
choice of normalization matters more than the weights: min--max scaling with
the arithmetic mean gives $\tau_b = 0.77$ with the chosen ranking and keeps 7
of the top 10. Leaving out cross-sector ties changes the top ten most
(7 of 10 stay).

\begin{table}[t!]
\centering
\begin{tabular}{rlrcr}
\toprule
Rank & Institution & Score & Rank range & Runs in top 10 \\
\midrule
1 & Vanderbilt University & 0.934 & 1--2 & 1.00 \\
2 & Open University of the Netherlands & 0.924 & 1--4 & 1.00 \\
3 & The University of Sydney & 0.904 & 3--6 & 1.00 \\
4 & Pennsylvania State University & 0.903 & 2--7 & 1.00 \\
5 & Harvard University & 0.878 & 2--8 & 1.00 \\
6 & University of Oxford & 0.871 & 5--10 & 0.97 \\
7 & University of California & 0.869 & 4--10 & 0.98 \\
8 & University of Virginia & 0.866 & 5--10 & 0.97 \\
9 & University of Illinois Chicago & 0.834 & 6--18.1 & 0.59 \\
10 & University of California San Diego & 0.826 & 9--14 & 0.41 \\
\bottomrule
\end{tabular}
\caption{\label{tab:impact} Top ten institutions by the composite score
(default weights, percentile ranks, arithmetic mean). The rank range is the
5th to 95th percentile of the rank over 300 runs with random weights; it can
be fractional because percentiles are interpolated.}
\end{table}

\subsection{The graphical interface} \label{sec:gui}

\begin{figure}[t!]
\centering
\includegraphics[width=\textwidth]{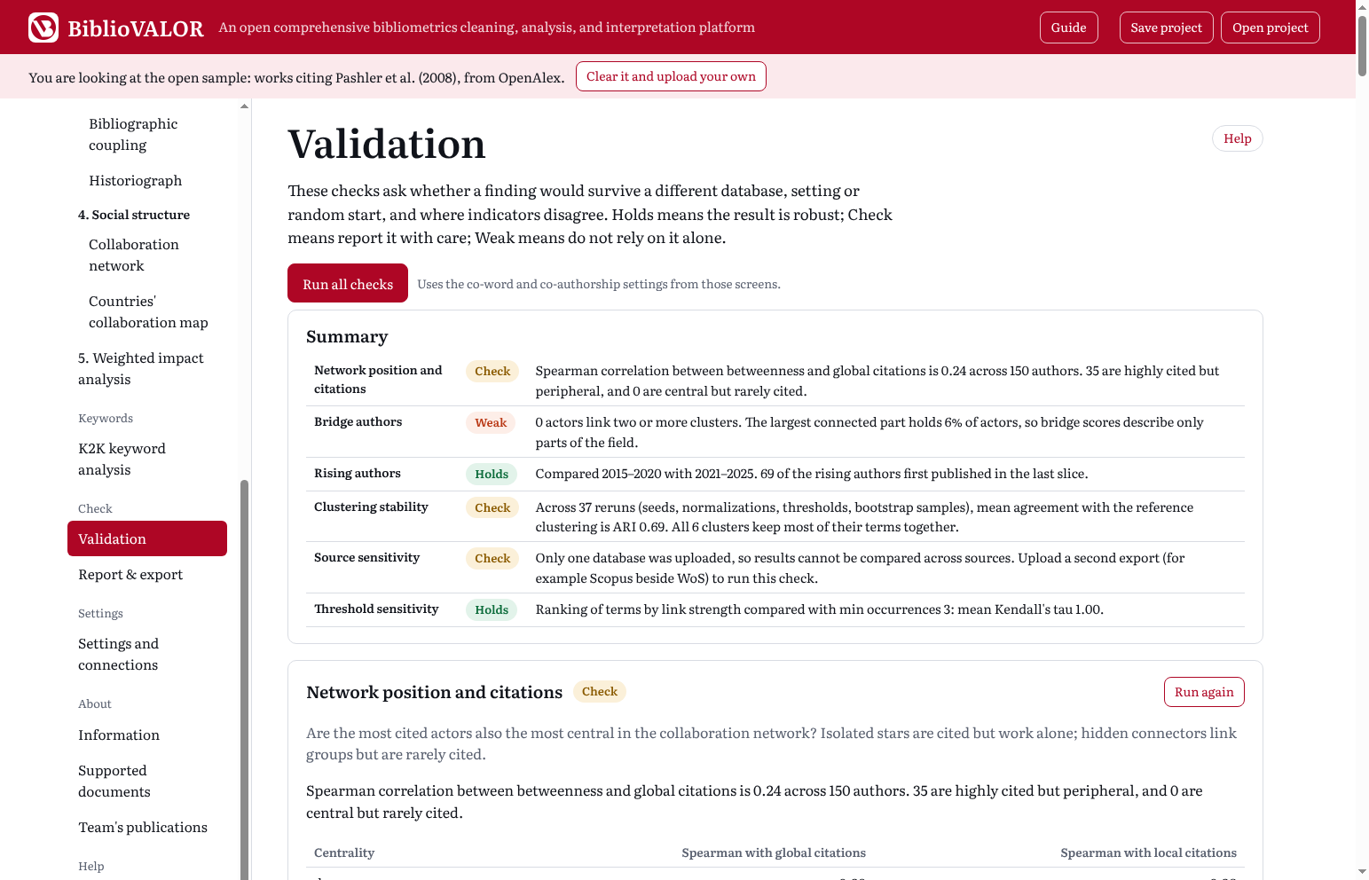}
\caption{\label{fig:gui} The Validation screen of the graphical interface
with the open sample.}
\end{figure}

In the web browser, the same analyses are reached from a menu that follows the
workflow: Project, Upload, Merge, Clean and Screening; then Analyse
(performance; conceptual, intellectual and social structure; weighted impact
analysis); then Keywords (K2K); then Check (Validation, and Report and export);
and finally Settings, About and the user guide (Figure~\ref{fig:gui}). Every screen has a help link to
its page in the user guide. Network maps can be edited by dragging
nodes, clusters and labels, choosing cluster shapes and hiding clusters, and
those edits are saved in the project file. The Report screen writes a methods
section from the data, decisions and settings, inserts the user's notes where
they belong, and marks each reviewer question of \citet{Hoang:2025} as
covered, needing the author's note, belonging to the results, or not used.
The full report in HTML contains the methods text, the PRISMA diagram, the
validation results and the contradiction list with the author's explanations.

\section[Comparison with bibliometrix and VOSviewer]{Comparison with \pkg{bibliometrix} and \pkg{VOSviewer}} \label{sec:comparison}

\subsection{Open sample}

Section~\ref{sec:illustration} already showed that, on the open sample, the
Leiden and Louvain implementations agree exactly and that \pkg{VOSviewer}'s
quality function gives a related but different partition.

\subsection{Scopus and Web of Science corpus}

\pkg{BiblioVALOR} 0.2.1 was compared with \pkg{bibliometrix} (development
version 5.6.0.9000 with \pkg{igraph} 1.6.0, in \proglang{R} 4.3.3) and with
\pkg{VOSviewer} 1.6.22 on a corpus on artificial intelligence and
mathematical problem solving: 781 \emph{Scopus} records (CSV with references,
in the reference layout \emph{Scopus} introduced in 2025) and 417 \emph{Web
of Science} records (full records with cited references), exported in
September 2026. The records are openly available on Zenodo
\citep{Hoang:2026data}, and the comparison scripts are provided with the
replication materials, so the comparison can be repeated; aggregate results
are reported here. Each program ran with its defaults unless a setting was matched.

Of 30 metrics compared in each single-database run, 13 were identical, 4
agreed within 1\%, and 13 differed for reasons that were traced
(Table~\ref{tab:compare}). Annual production, mean citations, mean document
age, growth rate over the same years, the top ten sources with their document
counts and $h$~indices, and the top ten documents by global citations were
identical for each database. Author $h$~indices agreed for 99.6\% of authors in
\emph{Scopus} (2,361 of 2,370) and 99.4\% in \emph{Web of Science} (1,428 of
1,437).

\begin{table}[t!]
\centering
\small
\begin{tabular}{p{4.4cm}llr}
\toprule
Metric & \emph{Scopus} & \emph{Web of Science} & Agreement \\
\midrule
Records read & 781 / 781 & 417 / 417 & Identical \\
Mean citations per document & 14.67 / 14.67 & 9.97 / 9.97 & Identical \\
Annual growth rate, same years (\%) & 1.06 / 1.06 & 1.66 / 1.66 & Identical \\
Top 10 sources with identical $h$~index & 10 of 10 & 10 of 10 & Identical \\
Authors with identical $h$~index & 2,361 of 2,370 & 1,428 of 1,437 & Within 1\% \\
Co-authors per document & 3.72 / 3.71 & 3.77 / 3.77 & Within 1\% \\
Co-occurrence edges on the same 50 terms (total weight) & 406 (700) / 406 (700) & 735 (913) / 735 (913) & Identical \\
Leiden clusters, same nodes and resolution (ARI) & 1.00 & 1.00 & Identical \\
Lotka exponent ($R^2$) & 3.21 (0.97) / 3.26 (0.99) & 3.66 (0.96) / 3.53 (0.94) & Explained \\
Distinct cited works & 33,687 / 29,653 & 18,609 / 17,694 & Explained \\
\bottomrule
\end{tabular}
\caption{\label{tab:compare} Selected metrics, \pkg{bibliometrix} /
\pkg{BiblioVALOR}. The full comparison is in the supplementary validation
report.}
\end{table}

\paragraph{Networks and clustering.} Given the same 50 keywords, the two
programs built identical co-occurrence networks. \pkg{BiblioVALOR}'s Leiden
at resolution 0.75, the value used by \pkg{bibliometrix}'s \fct{networkPlot},
reproduced \pkg{bibliometrix}'s Leiden partition exactly (ARI = 1.00 in the
\emph{Scopus}, \emph{Web of Science} and merged sets), and at resolution 1 it
reproduced \pkg{bibliometrix}'s Louvain partition exactly. The programs
differ in which 50 keywords they select by default: \pkg{bibliometrix} ranks
by degree and \pkg{BiblioVALOR} by occurrences, as \pkg{VOSviewer} does.
These 50-node networks split into only two clusters, so the test is narrow.

\paragraph[VOSviewer]{\pkg{VOSviewer}.} \pkg{VOSviewer} was run from its
command line on the same co-occurrence counts for six networks at resolutions
1, 0.75 and 0.5 with association strength. With \pkg{VOSviewer}'s similarity
and quality function, \pkg{BiblioVALOR}'s Leiden found \pkg{VOSviewer}'s
partition in 14 of 18 runs from a single start and in all 18 when keeping the
best of several starts, at the same quality value (ARI = 1.00). With the
modularity-based defaults the two agreed only moderately (ARI 0.13 to 0.70),
as expected from their different objectives; the \pkg{VOSviewer} and
\pkg{bibliometrix} defaults disagreed with each other to a similar degree
(ARI 0.64 to 0.92). After this test, \pkg{VOSviewer}'s clustering was added
as an option; with its defaults it matched \pkg{VOSviewer} in 17 of the 18
networks and, in the remaining one, settled on a partition with a quality
0.17\% lower.

\paragraph{Explained differences.} The differing metrics trace to counting
conventions, to limitations of \pkg{bibliometrix} on these data, and to cases
where \pkg{BiblioVALOR} joins records or cited references that
\pkg{bibliometrix} keeps apart. In the merged set, \pkg{bibliometrix} kept
four true duplicates (one pair differing only in the letter case of the DOI),
giving 914 records against 911, and assigned a single country to 103 records,
giving 10.83\% international co-authorship against 23.27\%; its own
per-database values agree with \pkg{BiblioVALOR}. \pkg{bibliometrix} counts
Hong Kong as China, keeps accents and hyphens in author names (so one author
can appear twice), and split the 2025 \emph{Scopus} reference layout at the
year, keeping fragments such as ``(2025)'' as references; fitting
\pkg{BiblioVALOR}'s Lotka formula to \pkg{bibliometrix}'s productivity table
gives \pkg{bibliometrix}'s exponent exactly. Joining spellings of one cited
work changes co-citation counts substantially: one frequently cited preprint
had 9 \emph{Scopus} co-citations in \pkg{bibliometrix} and 53 in
\pkg{BiblioVALOR}.

\paragraph{Faults found and fixed.} The real data exposed four faults that the
synthetic sample had not: the 2025 \emph{Scopus} reference layout was split
into author fragments (127,981 ``references'' for 781 records instead of
36,706, and 47 local-citation matches instead of 287); that layout could not
be matched to its \emph{Web of Science} spelling; \emph{arXiv} identifiers were
ignored unless written as DOIs; and a record without a DOI could join two
records with different DOIs. All four were corrected and covered by tests
before release 0.2.1. The thematic map, thematic evolution, factorial
analysis, historiograph and bibliographic coupling were not compared in this
round.

\section{Summary and discussion} \label{sec:summary}

\pkg{BiblioVALOR} brings the standard analyses of science mapping and a set
of robustness checks into one program that runs in the browser and in
\proglang{Node.js}, so that each map or ranking can be reported together with
evidence on how far it holds. On real data it reproduces \pkg{bibliometrix}
and \pkg{VOSviewer} where their conventions match, and every remaining
difference has been traced.

Several limitations should be stated. Release 0.2.1 is a preview; its
programming interface is the set of core modules shown in
Section~\ref{sec:illustration} rather than a packaged library with a single
entry point. Author names are matched by folding accents and hyphens without
disambiguation, and references without DOI, volume or page are matched on
first author, initial and year, which can join two works by one author in one
year. The validation flags use fixed cut-offs and are aids to reading the
evidence, not verdicts. The composite indicator without policy uptake data
measures research impact and network position only, its sector
classification relies on word rules applied to affiliations, and its default
weights are starting values. The comparison with \pkg{bibliometrix} used its
development version on one corpus and tested clustering on small networks.
Because everything runs in memory on the user's computer, very large exports
are limited by available memory, and the stability check, which reruns the
clustering dozens of times, can take a while; the number of bootstrap samples
can be lowered.

In the future, we aim to develop installable desktop applications for macOS and Windows, so users can work on multiple projects at the same time with minimal risk of interruption from the Internet connection or web browser crashing.

\section*{Computational details}

The results in this paper were obtained with \pkg{BiblioVALOR}~0.2.1 in
\proglang{Node.js}~22.24.0 on Linux (x86\_64). \pkg{BiblioVALOR} has no
dependencies beyond a modern web browser or \proglang{Node.js}~20 or later.
All random steps use fixed seeds, and two runs of the replication script give
identical output. The figures of the co-occurrence map and the stability
check are written as SVG files by the replication script. The open sample is
included in the software and archived at
\url{https://doi.org/10.5281/zenodo.25093069}. The \emph{Scopus} and
\emph{Web of Science} records used in Section~\ref{sec:comparison} are
archived at \url{https://doi.org/10.5281/zenodo.25433280}
\citep{Hoang:2026data}. The comparison in
Section~\ref{sec:comparison} used \pkg{bibliometrix}~5.6.0.9000 (GitHub
commit \code{e35af1c}) with \pkg{igraph}~1.6.0 in \proglang{R}~4.3.3 and
\pkg{VOSviewer}~1.6.22. The graphical interface was tested in Chrome.

\section*{Acknowledgments}

\pkg{BiblioVALOR}'s design learns from \pkg{bibliometrix} and
\pkg{Biblioshiny} \citep{Aria+Cuccurullo:2017}, which we acknowledge as its
basis; \pkg{BiblioVALOR} does not use their code and is not affiliated with
their authors. Map outlines come from Natural Earth (public domain) through
the \pkg{world-atlas} files. The development of this software receives no
funding. During the development of the software, the author used Claude Code
to structure the code and debug. During the drafting of this paper, the author used Claude Opus 5.5 to enhance the structure and improve grammar. The author takes full responsibility for the content of this
paper.

\bibliography{refs}

\section*{Affiliation}
\noindent
Anh-Duc Hoang\\
Vietnam Institute for Advanced Study in Mathematics, Hanoi, Vietnam\\
161 Huynh Thuc Khang, Lang Ward, Hanoi, 100000\\
RMIT University Vietnam, Ho Chi Minh City, Vietnam\\
702 Nguyen Van Linh Boulevard, Tan Hung Ward, Ho Chi Minh City 700000, Vietnam\\
E-mail: \email{duchoang@viasm.edu.vn}\\
ORCID: \url{https://orcid.org/0000-0002-0862-6724}\\
URL: \url{https://hoanganhduc.com/}

\end{document}